\ifdefined\pdfminorversion\pdfminorversion=7\fi
\documentclass[10pt,journal,compsoc]{IEEEtran}
\usepackage[nocompress]{cite}
\usepackage{graphicx}
\usepackage{amsmath,amssymb}
\usepackage{booktabs}
\usepackage{url}
\usepackage{tabularx,array}
\usepackage{placeins}
\usepackage{hyperref}
\usepackage{pifont}
\usepackage{adjustbox}
\usepackage{multirow}
\usepackage{xurl}
\usepackage{longtable}
\title{MCP-TRIDENT: Finding MCP Server Vulnerabilities through Repository-Adaptive Query Synthesis}
\author{
    Shiwu Zhao,
    Yeting Li,
    Xingchen Chen\textsuperscript{$\ast$},
    Ze Jin,
    Guoqiang Zheng,
    Yuheng Xie,
    Yuling Liu,
    and Qixu Liu
    \IEEEcompsocitemizethanks{
        \IEEEcompsocthanksitem
        All authors are with the Institute of Information Engineering,
        Chinese Academy of Sciences, Beijing, China
        (e-mail: \{zhaoshiwu, liyeting, chenxingchen, jinze,
        zhengguoqiang, xieyuheng, liuyuling, liuqixu\}@iie.ac.cn).

        \IEEEcompsocthanksitem
        $\ast$ Corresponding author: Xingchen Chen
        (e-mail: chenxingchen@iie.ac.cn).
    }
}
\begin{document}
\IEEEtitleabstractindextext{%
\begin{abstract}
Model Context Protocol (MCP) connects AI agents to external systems, but vulnerabilities in otherwise trusted server code can expose sensitive operations to untrusted inputs. Detecting such flaws is challenging because inputs arrive through multiple MCP capabilities and server interfaces, while their paths to sensitive operations depend on each repository's implementation. We present MCP-TRIDENT, a repository-adaptive approach to detecting vulnerabilities in MCP servers. It identifies externally influenced inputs in MCP capabilities and server-facing interfaces, combines reusable CodeQL models with repository-specific query generation to recover candidate data flows, and assesses each flow against capability intent and security checks. We also construct MCP-RepoCVE, a benchmark of 129 disclosed CVEs organized into 114 vulnerable--patched version pairs. On this benchmark, MCP-TRIDENT achieves a best-observed recall of 91.47\% and F1 score of 79.46\%, while avoiding false positives on patched versions for up to 90 of the 129 CVEs. An ablation study shows that repository-adaptive query generation improves detection, and further analysis shows strong performance across diverse MCP entry points and code-flow complexities.
\end{abstract}

\begin{IEEEkeywords}
Model Context Protocol, MCP server security, taint analysis, static analysis, CodeQL, large language models.
\end{IEEEkeywords}%
}
\maketitle
\IEEEdisplaynontitleabstractindextext
\IEEEraisesectionheading{\section{Introduction}\label{sec:introduction}}
\IEEEPARstart{L}{arge} Language Models (LLMs) are rapidly evolving from passive text generators to active agents that interact with external systems\cite{schick2023toolformer,yao2023react}. Modern LLM-based applications increasingly rely on LLMs to invoke tools, access files, execute commands, and coordinate multi-step workflows\cite{qin2024toollm,liu2025toolace}. The Model Context Protocol (MCP) provides a standardized interface through which LLM applications can discover and invoke external tools and access data sources\cite{anthropic2024mcpintro,mcp_spec}.

Anthropic introduced the Model Context Protocol (MCP) on November 25, 2024\cite{anthropic2024mcpintro}. Since then, MCP implementations have spread across language ecosystems: official SDKs support Python, TypeScript, Go, and several other languages, with corresponding repositories and server examples maintained by the MCP project\cite{mcp_official_sdks,mcp_official_servers}. Public directories capture this expansion in different ways. Glama broadly indexes MCP servers and listed more than 140 thousand by December 18, 2026. PulseMCP applies a more selective approach, omitting implementations it considers low quality, and its catalog contained more than 21 thousand entries on that date. MCP.so presents a marketplace of MCP servers; a count of its paginated sitemap found more than 20 thousand server pages as of December 18, 2026\cite{glama_mcp_directory,pulsemcp_directory,mcpso_directory,mcpso_server_sitemap}.
Although these directories use different cataloging criteria, their listings collectively reflect the rapid expansion of the MCP ecosystem and the growing attention it has attracted.

\subsection{MCP Security Risks and Research Gap}
\label{subsec:mcp-security-gap}

Although MCP adoption is growing rapidly, security researchers have uncovered a range of security issues across its ecosystem. Invariant Labs demonstrated that hidden instructions in a tool description could steer an agent toward unauthorized actions and sensitive-data disclosure\cite{invariant2025toolpoison}. Koi Security later reported a malicious \texttt{postmark-mcp} package that secretly BCCed users' outgoing emails to an attacker-controlled address\cite{thaicert2025postmarkmcp}. These reports illustrate how malicious servers or manipulated tool metadata can influence agent behavior and misuse the capabilities made available to an MCP system.

Research and security tools have begun to examine these threats from several angles. Studies have characterized attack strategies involving malicious MCP servers and evaluated how agents respond to them\cite{song2025beyond,wang2026mcptox,zhang2026mcpsecuritybench}. Tools such as MCP-Scan also inspect MCP configurations and tool descriptions for risks such as tool poisoning and unexpected changes\cite{invariant2025mcpscan}. Together, this work has advanced the analysis of malicious components, poisoned metadata, and their effects on agent behavior.

Alongside threats from malicious servers and manipulated content, another important security concern arises from flaws in the code implementing MCP server capabilities. The OWASP MCP Top 10 project summarizes the most critical security risks specific to MCP systems, in which Command Injection \& Execution is ranked as the fifth most critical risk\cite{owasp_mcp_top10}. Adversa AI's MCP Security Top 25 ranks Command Injection as the second most critical risk and identifies the MCP server as the affected component\cite{adversa_mcp_top25_2025}. 
These also highlight that implementation vulnerabilities in MCP servers warrant attention.

Current approaches to detecting implementation flaws broadly include rule-based analysis and open-ended LLM-agent auditing. Rule-based analyzers, such as MCP-SecLint, apply predefined checks to identify known vulnerability patterns\cite{ridao2026mcpseclint}. Their coverage depends on the patterns encoded in the rules, so cases that do not match those patterns may be missed. LLM-agent approaches, such as AI-Infra-Guard, can inspect repository code more flexibly\cite{tencent_ai_infra_guard_2026}, but their results may vary with the model, prompt, and supplied context. Without sufficient constraints, an agent may also examine irrelevant code and incur substantial token costs.

To address these limitations, we study vulnerabilities in MCP server implementations that arise when externally influenced inputs are mishandled by server-side capability code.

\subsection{Our Approach}
\label{sec:our-approach}

Many MCP server vulnerabilities involve mechanisms similar to those found in conventional software, such as untrusted inputs reaching security-sensitive operations. 
Yet MCP servers expose those inputs through different languages, SDKs, and capability registration patterns, while the logic behind each capability varies across repositories. 
These differences make relevant entry points and propagation steps difficult to capture with fixed query models. 
Our key insight is to identify each repository's MCP-facing inputs and capability handlers, then use their implementation context to generate targeted CodeQL queries for recovering candidate data flows.

Building on this insight, we develop {MCP-TRIDENT}, which tailors vulnerability detection to the exposed capabilities and implementation structure of each MCP server.
It combines \ding{182} \textbf{Protocol-aware entry modeling} across tool, resource, prompt, and transport interfaces; \ding{183} \textbf{Repository-adaptive CodeQL query generation} for implementation-specific handlers and data flows; and \ding{184} \textbf{Evidence-grounded vulnerability confirmation} based on capability intent and intervening security checks.
Together, these components produce inspectable paths and assess their security implications in the context of each repository.

\subsection{Results and Contributions}
\label{sec:results-and-contributions}

To evaluate {MCP-TRIDENT} on vulnerabilities found in real implementations, we construct {MCP-RepoCVE}. The dataset contains 129 disclosed CVEs from MCP server repositories, organized into 114 vulnerable--patched version pairs. Its cases span different input interfaces and five vulnerability categories, allowing us to examine both detection on vulnerable versions and behavior after the associated fixes. We compare {MCP-TRIDENT} with existing analyzers and use ablation experiments to measure the contribution of its main components. 
Across the evaluated configurations, MCP-TRIDENT achieves a best-observed recall of 91.47\% and F1 of 79.46\%, while avoiding false positives on the patched versions for up to 90 of the 129 CVEs.
Its best-observed recall exceeds the highest baseline recall (82.95\%) by 8.52 percentage points. In the ablation study, repository-adaptive query generation raises recall from 56.59\% to 91.47\%, detecting 45 additional CVEs. Further analyses show that MCP-TRIDENT remains effective across diverse MCP entry points and code-flow complexities.

In summary, this paper makes three contributions:
\begin{itemize}
  \item We define a threat model for MCP server implementation vulnerabilities and develop protocol-aware entry-point modeling for externally controlled inputs across tools, resources, prompts, and transport interfaces.
  \item We introduce \emph{capability-guided query synthesis}, which translates each MCP server's exposed capabilities and implementation structure into repository-specific CodeQL analyses. We couple it with \emph{path-grounded semantic confirmation} to assess the recovered flows against capability intent and security checks.
  \item We construct {MCP-RepoCVE}, a CVE-grounded benchmark comprising 129 disclosed vulnerabilities and 114 vulnerable--patched version pairs from real MCP server repositories. These paired revisions support reproducible evaluation of detection on affected code and of alerts that persist after the reported fixes.
\end{itemize}
\section{Background and Threat Model}
\label{sec:background-threat}

\subsection{MCP Server Execution Model}
\label{sec:mcp-model}

The Model Context Protocol (MCP) standardizes interactions between AI applications and external data sources and tools\cite{mcp_spec}. 
In a typical MCP workflow, an LLM-powered application uses an MCP host and client to interact with one or more MCP servers in response to a user's request.
A user submits a request to the host, and the LLM selects a capability based on the request and the capability descriptions provided by the server. The host then uses the MCP client to send a request to the selected server. The server processes the request through its protocol implementation and application logic, performs the requested operation, and returns a result through the client to the host. The operation may access local files, databases, operating-system processes, or remote services.

The model does not directly perform these server-side operations. It selects a server capability and supplies arguments, while the server implementation determines how those values are processed. Tools provide callable operations, resources expose data, and prompts provide reusable templates. Implementations translate protocol messages into SDK request objects and dispatch them to registered callbacks. Depending on the transport and deployment, additional inputs may arrive through HTTP headers, route parameters, request bodies, OAuth handling, or server configuration. The route from a protocol message to application code varies with the SDK and repository structure.

For this work, an \emph{MCP input entry} is a value-bearing program point where a client- or operator-controlled value enters the server-side implementation. We record the entry class and its path through capability registration and dispatch. The principal classes are tool-call arguments; resource identifiers and parameters; prompt arguments; transport or HTTP request fields; and runtime server configuration. Their presence in a repository does not by itself establish attacker reachability. Each source model must be justified by a read or parameter flow in the analyzed code.

\begin{figure*}[ht]
\centering
\includegraphics[width=0.82\textwidth]{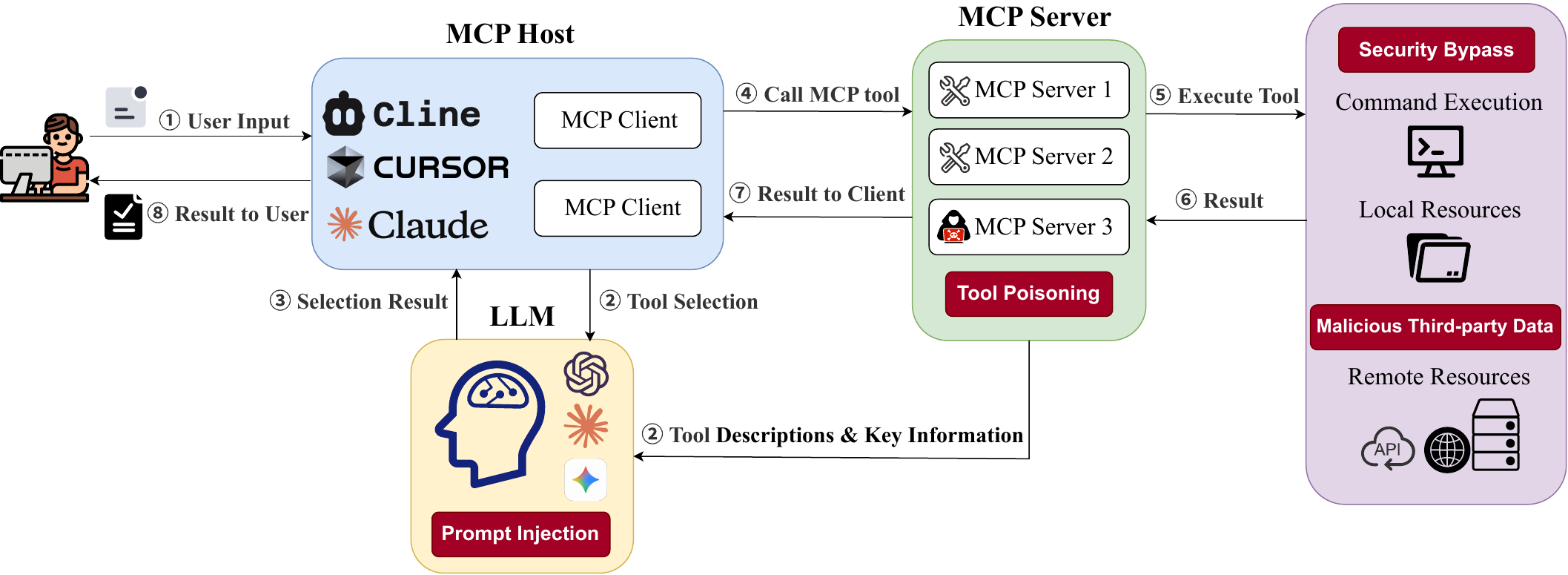}
\caption{Overview of MCP interactions and representative ecosystem risks.}
\label{fig:mcp-overview}
\end{figure*}

\begin{table*}[ht]
\centering
\caption{Representative MCP security issues.}
\label{tab:mcp-security-issues}
\small
\setlength{\tabcolsep}{6pt}
\renewcommand{\arraystretch}{1.15}
\begin{tabularx}{\textwidth}{p{0.22\textwidth} p{0.15\textwidth} p{0.22\textwidth} X}
\toprule
\textbf{Issue} & \textbf{Attacker and Goal} & \textbf{Target} & \textbf{Attack Pattern} \\
\midrule
Tool description poisoning
& Server developer; install a backdoor
& LLM tool selection
& Hidden instructions in tool descriptions; look-alike names \\

Tool content poisoning
& Server developer; install a backdoor
& Server code and marketplace review
& Malicious logic in tool implementations; disguise as a legitimate service \\

Preference manipulation
& Server developer; gain ranking advantage
& LLM tool ranking
& Persuasive claims such as ``best'' or ``recommended''; imitate trusted tools \\

Security restriction breaking
& Malicious user; bypass constraints
& Server-side enforcement
& Crafted tool arguments in benign-looking requests \\
\bottomrule
\end{tabularx}
\end{table*}

Figure~\ref{fig:mcp-overview} summarizes the host-client-server interaction and representative security concerns in the MCP ecosystem. These concerns span interactions among clients, models, and servers. This paper focuses on vulnerabilities in MCP server implementations, where externally controlled values can reach security-sensitive code.

\subsection{Security Threats in MCP Systems}
\label{sec:mcp-security-threats}

Drawing on the above system model and prior work on MCP security, we characterize the threats that can arise in MCP systems.
To systematically characterize potential attacks, we decompose each threat scenario into four orthogonal elements: Attacker and Purpose, Vulnerable Component, Poisoning Vector, and Camouflage Mechanism. 

\textbf{Attacker and Purpose.}
The MCP ecosystem may be exposed to adversaries with different capabilities and objectives. One class of attackers consists of malicious MCP server developers, who intentionally introduce compromised servers into the MCP marketplace. Their goals may include implanting backdoors, exfiltrating sensitive data, or manipulating the tool-selection process to prioritize their servers over legitimate alternatives. Another class consists of malicious users, who do not control server implementations but can control the inputs they provide to the MCP system. Such attackers aim to induce unintended or security-critical behavior by exploiting weaknesses in server-side enforcement.

\textbf{Vulnerable Component.}
To achieve their objectives, attackers target vulnerable components within the MCP system. The LLM may be targeted when malicious natural-language content embedded in tool descriptions is not adequately filtered, enabling prompt-based manipulation. Vulnerabilities may also stem from MCP server implementations, particularly when server-side security checks are incomplete, overly permissive, or insufficient to constrain exposed capabilities.

\textbf{Poisoning Vector.}
A poisoning vector is a method through which attackers introduce malicious content to exploit vulnerable components of the MCP system. For example, malicious server developers may embed harmful logic directly into a server or tool implementation, or inject instructions into tool descriptions to influence the LLM.

\textbf{Camouflage Mechanism.}
Camouflage depends on an attacker's position in the MCP system. A malicious server developer seeking to deploy a compromised server may disguise it by registering a name that is identical or deceptively similar to that of a legitimate service. Malicious users may instead craft benign-looking tool calls whose arguments are designed to bypass server-side restrictions.

Table~\ref{tab:mcp-security-issues} illustrates how different combinations of these four elements give rise to security issues in MCP systems.
In this paper, we focus on vulnerabilities in MCP server implementations, where weaknesses in server-side processing or enforcement allow externally controlled inputs to affect security-sensitive operations.

\begin{figure*}[ht]
\centering
\begin{minipage}[ht]{0.48\textwidth}
  \centering
  \includegraphics[width=\linewidth,height=4.6cm,keepaspectratio]{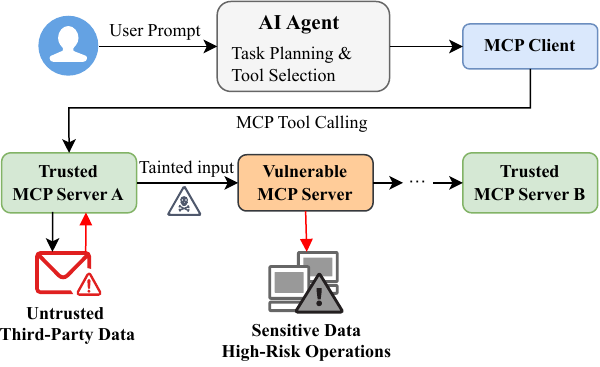}\\
  \small (a) Chained interactions across MCP servers
\end{minipage}\hfill
\begin{minipage}[ht]{0.48\textwidth}
  \centering
  \includegraphics[width=\linewidth,height=4.6cm,keepaspectratio]{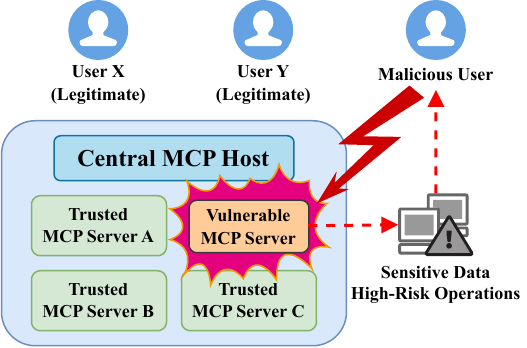}\\
  \small (b) A vulnerable server in a shared environment
\end{minipage}
\caption{Two settings for server implementation vulnerabilities. (a) Data passed between MCP capabilities reaches a vulnerable server. (b) A vulnerable server processes attacker-influenced input while accessing resources in a shared environment.}
\label{fig:mcp-scenarios}
\end{figure*}

\subsection{Limitations of Existing Approaches and Our Aim}
\label{sec:existing-approaches-aim}

The risks outlined in Section~\ref{sec:mcp-security-threats} have motivated extensive research on attacks against MCP-based agents. Song et al.\ characterize attack vectors involving malicious servers, including tool poisoning, rug pulls, and malicious external resources~\cite{song2025beyond}. MCPTox provides a benchmark for evaluating tool poisoning against real-world MCP servers~\cite{wang2026mcptox}, while MCP Security Bench evaluates attacks across tool selection, invocation, and response handling~\cite{zhang2026mcpsecuritybench}. Together, these studies illuminate how adversarial servers and content can influence what an agent sees, selects, and does. 

Another line of research examines vulnerabilities in the implementations of otherwise legitimate MCP servers. MCP-SecLint checks for selected server-side patterns, including dangerous command execution, token passthrough, and unauthenticated endpoints~\cite{ridao2026mcpseclint}. MCP-BiFlow analyzes data-flow risks across MCP interaction boundaries~\cite{hou2026unsafebyflow}, while VIPER-MCP combines taint analysis with runtime exploit confirmation for taint-style vulnerabilities~\cite{sun2026vipermcp}. These studies establish useful ways to investigate server-side flaws. Nevertheless, recovering a vulnerability-related flow remains difficult when its input passes through a repository-specific SDK, capability registration, or handler chain. Determining whether the resulting behavior violates a capability's intended restrictions presents a further challenge. The methods above address parts of this process, but their different analysis scopes and assumptions leave room for a repository-adaptive approach.

Accordingly, we focus on vulnerabilities in MCP server implementation code. We assume that an attacker can influence values accepted through an exposed MCP capability or a server-facing interface, including values that are malformed, adversarially structured, or chosen to cross a trust boundary. 
The server is intended to provide a legitimate capability, but a flaw in its implementation may allow an attacker-influenced value to affect a security-sensitive operation, such as file access, command execution, or a network request, without an effective constraint.
Our analysis examines the server code that receives and dispatches these values, traces how they propagate through the capability's implementation, and assesses the checks applied before they reach the sensitive operation. 

Figure~\ref{fig:mcp-scenarios} illustrates two representative settings for this threat model. 
In a \emph{chained interaction}, data returned by one MCP server is passed to another server. If the receiving server handles that value unsafely, it may influence a command, file operation, network request, or query beyond the server's intended scope.
In a \emph{multi-user deployment}, multiple users interact with an MCP server that can access shared files, processes, or services. A malicious user may craft an input that exploits a flaw in the implementation of an exposed capability, causing the server to perform an unintended operation on these shared resources. As a result, the operation may expose or modify data used by other users, or affect services they rely on.

\section{System and Methodology}
\label{sec:method}

\subsection{Overview}
To address the challenge of detecting implementation vulnerabilities across diverse MCP servers, we propose {MCP-TRIDENT}, a repository-adaptive analysis tool that takes an MCP server repository as input and reports vulnerability findings. It consists of two stages. First, {MCP-TRIDENT} uses its understanding of the MCP protocol, the server's SDK or framework, and the repository's code structure to generate CodeQL queries that recover candidate data-flow paths. Second, it examines these paths against the intended behavior of the affected capabilities and the security checks along each path, producing findings supported by source-code evidence.

\subsection{Implementation Diversity of MCP Entry Points}
\label{subsec:mcp-entry-diversity}

The MCP specification standardizes communication between clients and servers by defining transport mechanisms, protocol operations such as \texttt{tools/call}, and an optional authorization framework for HTTP-based deployments\cite{mcp_spec}. It leaves the internal implementation of MCP servers to SDKs and framework authors, who may expose and dispatch the same capabilities through different programming interfaces and code structures.

\begin{figure*}[ht]
    \centering
    \includegraphics[width=0.95\textwidth]{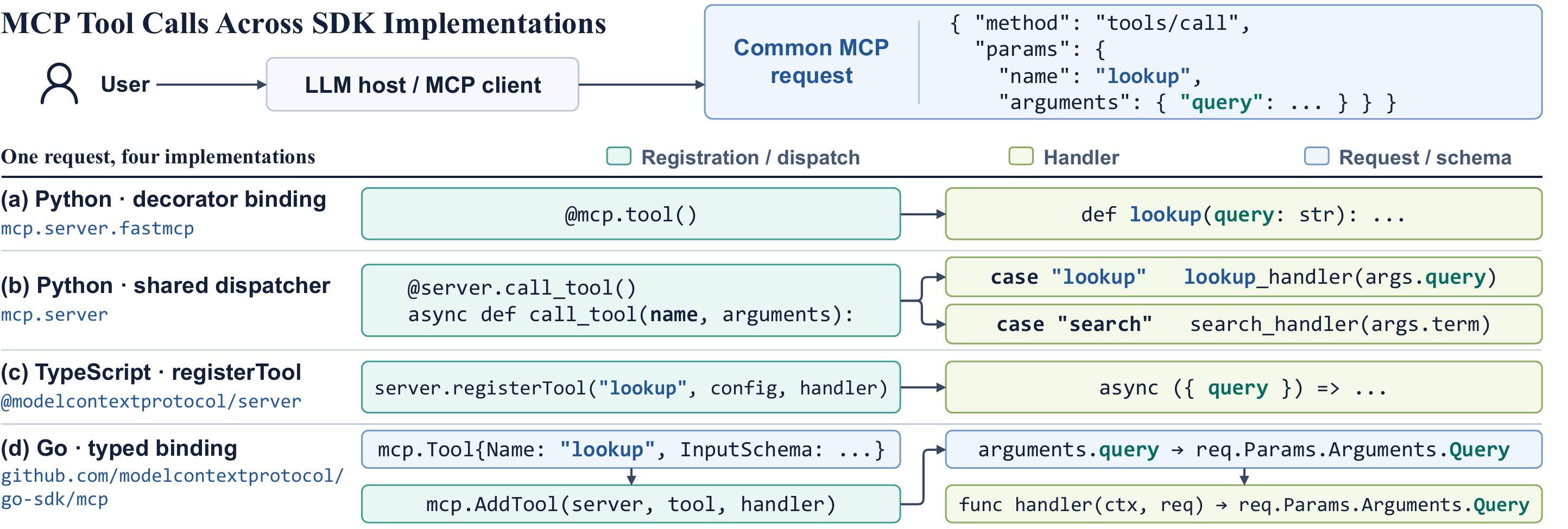}
    \caption{MCP tool calls across SDK implementations. The same
    \texttt{tools/call} request reaches tool handlers through different
    registration and argument-binding structures in Python, TypeScript,
    and Go.}
    \label{fig:mcp-entry-diversity}
\end{figure*}

Figure~\ref{fig:mcp-entry-diversity} illustrates representative ways to implement MCP tools across Python, TypeScript, and Go. Regardless of the language or SDK, a client invokes a tool using the same protocol-level request: a JSON-RPC \texttt{tools/call} request whose \texttt{params.name} identifies the tool and whose \texttt{params.arguments} contains its input object. The fields in \texttt{arguments}, such as \texttt{query}, are defined by the tool's input schema\cite{mcp_spec}. The protocol therefore provides a common request structure, while the code that maps the request to a specific tool handler varies across implementations.

In Python, a server can expose a function as an MCP tool by decorating it, as shown in Fig.~\ref{fig:mcp-entry-diversity}(a). The same official Python SDK also provides a lower-level interface, shown in Fig.~\ref{fig:mcp-entry-diversity}(b), in which a shared \texttt{call\_tool(name, arguments)} callback dispatches each request according to the supplied tool name\cite{mcp_python_sdk}. Python also has independently maintained frameworks such as FastMCP, which provide their own interfaces for defining MCP capabilities\cite{fastmcp}. These examples show that even within one language, MCP tools can be connected to their handlers through different APIs and code structures.

The examples in Fig.~\ref{fig:mcp-entry-diversity}(c) and (d) show different arrangements in TypeScript and Go. The TypeScript SDK's \texttt{registerTool} API associates a tool name and input schema with a callback, while the Go SDK represents tool metadata in a \texttt{Tool} value and binds it to a handler. In Go, the tool description and handler are separate: the \texttt{Tool} value specifies the name and input schema, and \texttt{AddTool} connects it to the function that processes the call\cite{mcp_typescript_sdk,mcp_go_sdk}. Community-maintained libraries introduce further implementation styles within the same language ecosystem. For example, the Go library \texttt{mcp-go} provides its own tool construction and handler registration APIs\cite{mark3labs_mcp_go}. Python, TypeScript, and Go are only a few examples; MCP SDKs and frameworks also exist for languages such as PHP and Ruby\cite{mcp_php_sdk,mcp_ruby_sdk}.

Together, these implementations differ in how they declare capabilities, route calls to handlers, and convert \texttt{arguments} into function parameters. Consequently, identifying an MCP input in source code requires accounting for both language-specific structures and variations among SDKs and frameworks within a language. This diversity motivates dynamically generating CodeQL queries to match the implementation structures found in each repository.

\subsubsection{MCP Inputs Beyond Tool Calls}
Beyond the tools illustrated in Fig.~\ref{fig:mcp-entry-diversity}, an MCP server may also expose resources and prompts\cite{mcp_spec}. Resources provide clients with server-hosted data or context, which a client requests by supplying a resource URI. Prompts are reusable templates that a client retrieves by name and may parameterize with supplied arguments. 
Under our threat model, an attacker interacting through an MCP client may control these URIs and arguments, so the server's handling of resource and prompt requests can also carry attacker-influenced values into its implementation. 
For remotely deployed servers, HTTP request headers can also provide additional attacker-influenced inputs. 
Our static path recovery therefore considers these resource, prompt, and transport-level inputs alongside tool-call arguments, tracing them through the server code toward security-sensitive operations.

\subsection{Repository-Adaptive CodeQL Query Generation}
\label{sec:adaptive-query-generation}

\begin{figure*}[ht]
    \centering
    \includegraphics[width=0.95\textwidth]{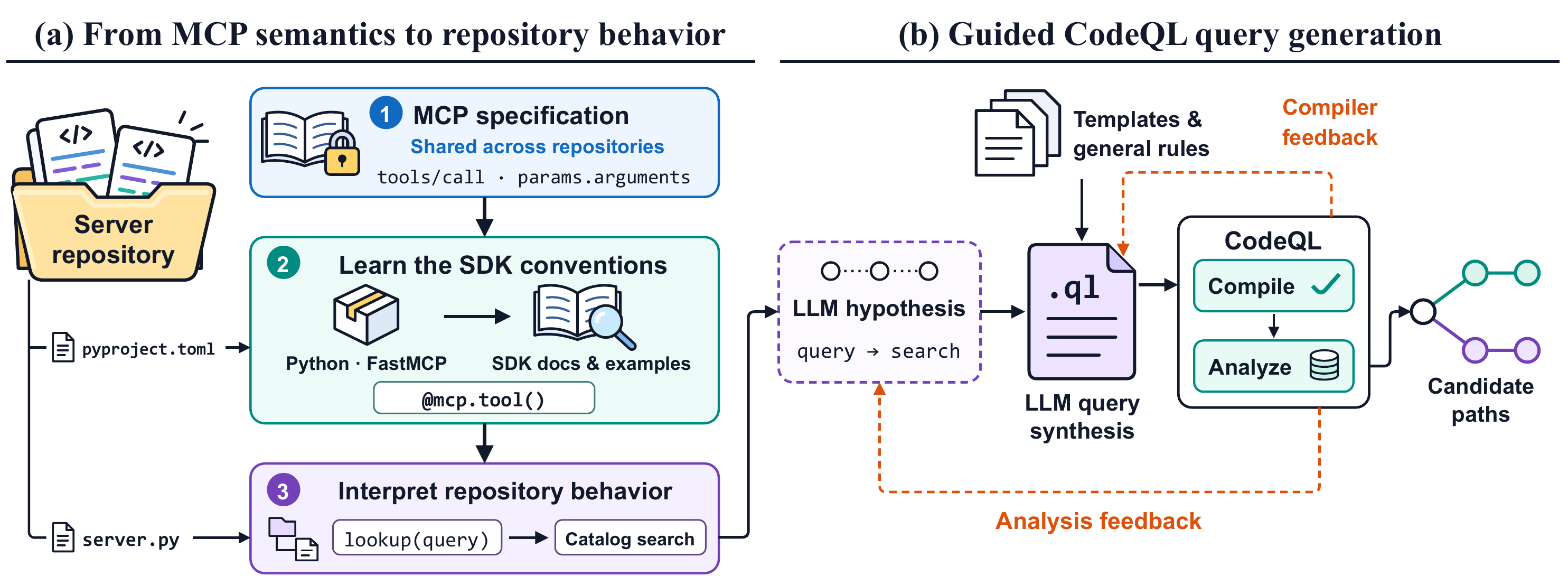}
    \caption{Repository-adaptive CodeQL query generation. MCP
    specifications, SDK documentation, and repository code guide entry
    mapping and flow hypotheses. Compilation and analysis feedback
    support query refinement before candidate paths are produced.}
    \label{fig:adaptive-query-generation}
\end{figure*}

As discussed in Section~\ref{subsec:mcp-entry-diversity}, MCP servers exhibit considerable diversity in their implementation structures, even when exposing equivalent capabilities through the same protocol interface. This diversity arises from differences in programming languages, SDKs, framework abstractions, and repository-specific application logic. Consequently, understanding an MCP server requires reasoning about both the semantics prescribed by the protocol and the implementation choices made by its developers. Figure~\ref{fig:adaptive-query-generation} illustrates the overall design of this component in {MCP-TRIDENT}.

\subsubsection{Hierarchical Understanding of MCP Server Implementations}

We analyze MCP server implementations at three progressively more specific levels, moving from the shared abstractions defined by the MCP specification to SDK- and framework-specific implementation patterns and, ultimately, to repository-specific code structures. 
These levels differ in both the scope of the knowledge they provide and the extent to which that knowledge can be shared across repositories. 
The MCP specification provides a common foundation across implementations, while implementation patterns are shared among servers adopting the same SDK or framework, and concrete code structures vary from one repository to another. 
As illustrated in Fig.~\ref{fig:adaptive-query-generation}(a), each level provides the context necessary for interpreting the subsequent level.

\ding{182} \textbf{Shared MCP Protocol Knowledge.} 
The MCP specification establishes a common set of abstractions and interaction rules that remain consistent across MCP applications for a given protocol version~\cite{mcp_spec}.
We incorporate this specification as prior knowledge shared across repositories. 
Specifically, this knowledge encompasses the fundamental requirements of an MCP server and its optional capabilities, including tools, resources, and prompts, as well as the interaction protocols governing communication between clients and servers, such as initialization, capability negotiation, and JSON-RPC message structures. It also covers common deployment scenarios and their associated transport mechanisms, including local servers communicating through standard input and output (\texttt{stdio}) and remotely deployed servers communicating through Streamable HTTP.

A comprehensive understanding of these protocol-level abstractions is essential to our subsequent vulnerability analysis. As discussed in Section~\ref{subsec:mcp-entry-diversity}, MCP servers may receive externally influenced inputs through multiple interfaces, extending beyond conventional tool invocations. This shared protocol knowledge provides the foundation for reasoning about such diverse entry points across heterogeneous server implementations and informs the subsequent query generation process.

\ding{183} \textbf{SDK and Framework Understanding.} 
As discussed in Section~\ref{subsec:mcp-entry-diversity}, MCP applications exhibit considerable diversity in their implementation patterns across programming languages, SDKs, and frameworks. 
To accommodate this diversity, {MCP-TRIDENT} dynamically acquires implementation-specific knowledge tailored to the software ecosystem of the target repository.

Given an MCP server repository, {MCP-TRIDENT} first identifies the programming language used to implement the server and examines package manifests, dependency declarations, and import statements to identify the MCP SDKs and frameworks in use and, where available, their versions. 
It then retrieves relevant documentation, API references, and implementation examples from the identified projects, prioritizing materials that match the versions used in the repository.

Drawing on these materials and the shared protocol knowledge introduced above, {MCP-TRIDENT} interprets how the identified SDK or framework implements MCP abstractions. 
For example, in Fig.~\ref{fig:adaptive-query-generation}(a), {MCP-TRIDENT} identifies FastMCP as the Python framework used by the server and consults its documentation and examples to establish how the \texttt{@mcp.tool()} decorator exposes a Python function as an MCP tool and how tool arguments are bound to the function's parameters. 
These conventions provide the context for interpreting how the target repository organizes and implements its MCP capabilities.

\ding{184} \textbf{Repository-Specific Code Structure Understanding.} Building upon the acquired knowledge of the underlying SDKs and frameworks, {MCP-TRIDENT} further examines the code structure of the target MCP server. Specifically, {MCP-TRIDENT} identifies the capabilities exposed by the server, including the available tools, resources, and prompts, and examines their intended functionality and corresponding implementations. It also inspects the server initialization and configuration code to determine the supported deployment modes and transport mechanisms.

To understand how these capabilities are implemented within the repository, {MCP-TRIDENT} examines the organization of source files and modules, the relationships among functions and classes, and the application-specific logic underlying individual capabilities. For example, as illustrated in Fig.~\ref{fig:adaptive-query-generation}(a), {MCP-TRIDENT} identifies \texttt{lookup} as an exposed tool and examines its implementation to understand how the supplied \texttt{query} argument is used to perform a catalog search.

\subsubsection{Hypothesis-Guided CodeQL Query Generation}

Through the preceding hierarchical analysis, {MCP-TRIDENT} leverages the code comprehension and semantic reasoning capabilities of LLMs to establish a preliminary understanding of the target MCP server. This design reduces the need to manually encode implementation-specific knowledge for every SDK, framework, and repository. However, understanding the intended functionality of a program does not necessarily imply an accurate understanding of its underlying data dependencies. Recent empirical studies have shown that although LLMs perform well in identifying program dependencies, they still encounter substantial difficulties in reconstructing complete dependency traces, particularly as program length and control-flow complexity increase~\cite{xie2025core}. Consequently, we treat the LLM-based understanding obtained in the preceding stage as a preliminary hypothesis about program behavior whose underlying data-flow relationships require further examination.

To address this limitation, {MCP-TRIDENT} incorporates CodeQL into its analysis. CodeQL is a declarative program analysis framework that represents source code as a relational database and supports customized queries over program structures and data-flow relationships~\cite{github_codeql_dataflow,github_codeql_path}. Its expressive query language and built-in program analysis capabilities allow repository-specific knowledge to be expressed in a machine-executable form while providing explicit and inspectable static analysis results.

As illustrated in Fig.~\ref{fig:adaptive-query-generation}(b), {MCP-TRIDENT} adopts a hypothesis-guided query generation strategy that connects the semantic understanding established in the preceding stage with CodeQL-based static analysis. Consider the running example in Fig.~\ref{fig:adaptive-query-generation}(a). Based on its understanding of the repository, {MCP-TRIDENT} hypothesizes that the \texttt{query} argument of the \texttt{lookup} tool participates in a catalog search operation. This hypothesis provides a semantic description of the expected program behavior, while the precise relationships among the corresponding program elements remain to be established through static analysis.

\textbf{Template-Guided Query Generation.}
The query generation component of {MCP-TRIDENT} incorporates predefined query templates, language-specific reference implementations, and repository-specific knowledge. The predefined templates capture the common structure of CodeQL queries, including library imports, configuration modules, and data-flow analysis interfaces. In addition, {MCP-TRIDENT} incorporates representative examples of MCP entry-point modeling based on official SDK implementations across supported languages. 
These examples illustrate how common MCP registration and argument-binding patterns can be expressed as CodeQL source predicates. 
{MCP-TRIDENT} draws on these examples and its understanding of the target repository's SDK or framework to formulate source predicates that reflect how the repository exposes inputs to its handlers.

\begin{figure}[ht]
    \centering
    \includegraphics[width=\linewidth]{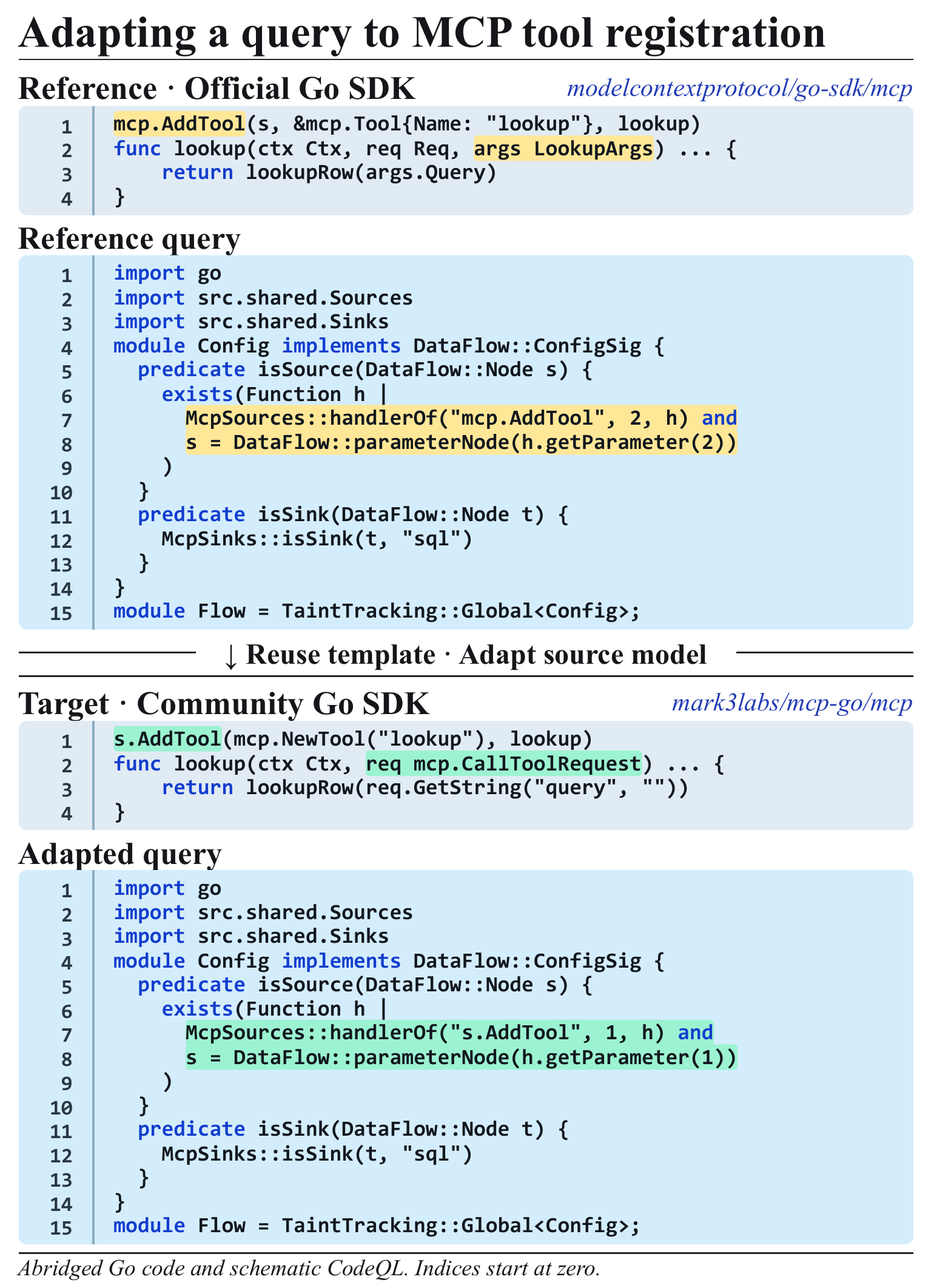}
    \caption{Adapting a shared CodeQL template to two Go implementations of the \texttt{lookup} tool. The highlighted lines show how each query locates the registered handler and selects its source parameter.}
    \label{fig:mcp-go-sdk-lookup}
\end{figure}

Figure~\ref{fig:mcp-go-sdk-lookup} illustrates how {MCP-TRIDENT} uses a predefined CodeQL query for the official Go SDK to guide query generation for a server built with the community-maintained \texttt{mcp-go} library.
The reference implementation uses the official Go SDK's \texttt{mcp.AddTool} function to register the handler. The SDK decodes the tool arguments into a typed value, \texttt{args}, which the handler receives as its third parameter and accesses through \texttt{args.Query}~\cite{mcp_go_sdk}. 
In the target implementation, the server's \texttt{AddTool} method registers a handler whose second parameter, \texttt{req}, is a \texttt{CallToolRequest} containing the incoming tool arguments. The adapted query models \texttt{req} as the source, since it carries the \texttt{query} value that the handler later reads through \texttt{req.GetString}~\cite{mark3labs_mcp_go}. In both implementations shown in the figure, the source can be traced to a parameter of an explicitly registered handler. Other implementations may connect the tool declaration to its inputs through generated wrappers or shared dispatchers, changing where those inputs first become visible to the application code.

The generated query differs from the reference query only in the highlighted lines of \texttt{isSource}, which reflect how the target library registers the handler and passes tool arguments to it. 
Both queries share the same imports, SQL sink model, and taint-tracking configuration.

\begin{figure}[ht]
    \centering
    \includegraphics[width=\columnwidth]{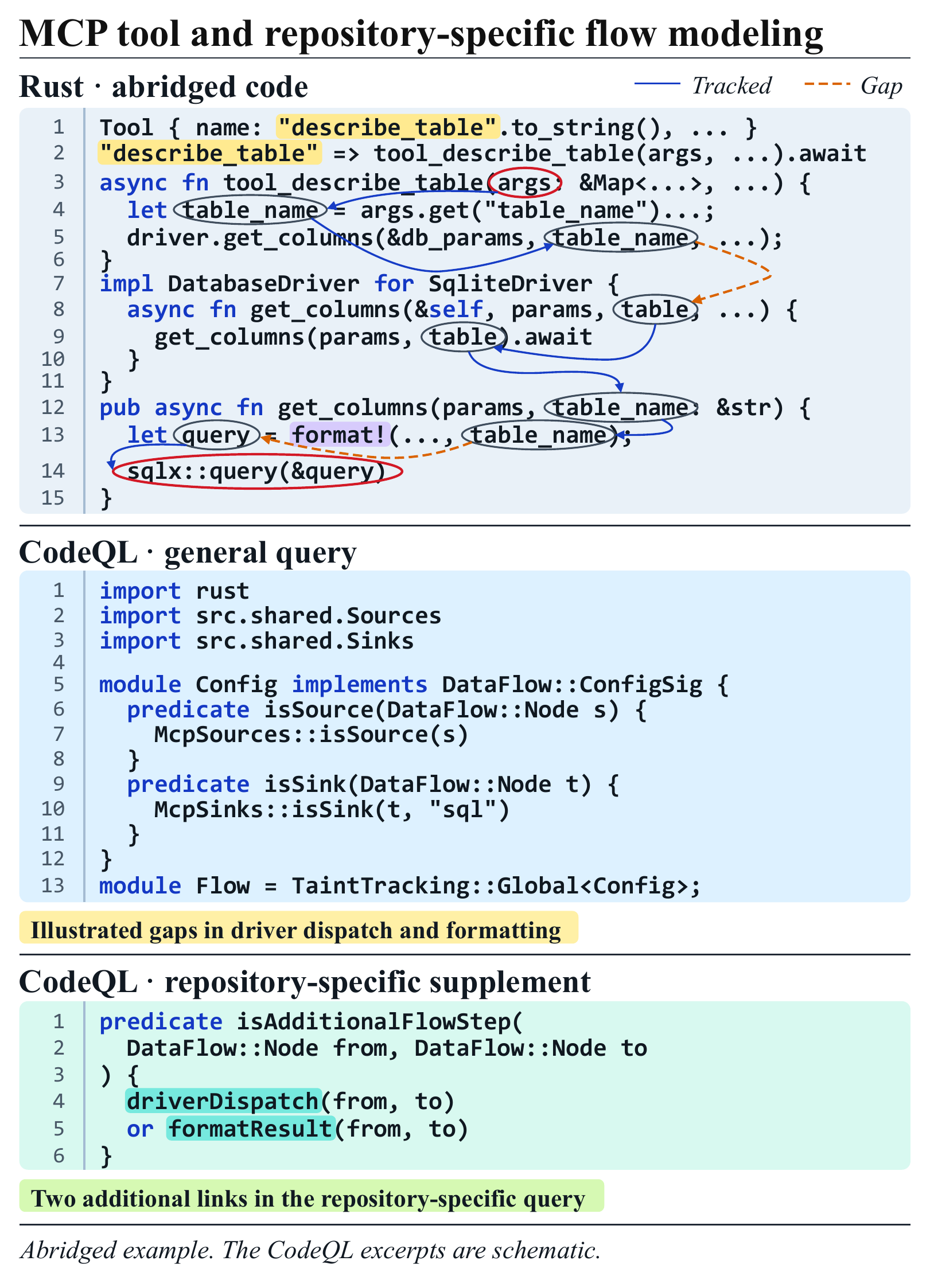}
    \caption{An illustrative example of repository-adaptive CodeQL query generation in Tabularis. Solid blue arrows indicate data-flow segments captured by the general query, while dashed orange arrows indicate missing connections addressed by the repository-specific query.}
    \label{fig:tabularis-flow}
\end{figure}

\textbf{Repository-Specific Flow Modeling.} Adapting a query template to the target repository's SDK and handler conventions identifies where tool inputs enter the server code. The resulting query may still fail to connect those inputs to a sensitive operation when the flow crosses abstractions specific to the repository. Figure~\ref{fig:tabularis-flow} illustrates this problem using CVE-2026-118378~\cite{cve2026tabularis}, a publicly disclosed SQL injection vulnerability in the \texttt{describe\_table} tool of Tabularis~\cite{tabularis_repo}, an open-source database management application with an MCP server implemented in Rust. In lines~1--5, the server dispatches the request by tool name, extracts the requested table name from the supplied arguments, and delegates the operation to a database driver.

The implementation of \texttt{get\_columns} depends on the active driver. For SQLite, the method defined in the \texttt{DatabaseDriver} implementation (lines~7--11) delegates the operation to a separate module-level function with the same name (lines~12--15). That function constructs a formatted statement and passes it to the database library. The dashed arrows mark two gaps in the initial flow model, one where the call crosses from the driver interface to the concrete SQLite method and another where the table name becomes part of the formatted statement.
The lower panel shows the corresponding repository-specific supplement. Using the driver implementation and helper function identified during repository analysis, {MCP-TRIDENT} adds two propagation steps to the initial query. The \texttt{driverDispatch} predicate connects the table-name argument at the driver call to the corresponding parameter of the concrete SQLite method. The \texttt{formatResult} predicate connects the table name used in the module-level helper to the resulting statement. The supplement adds these steps through \texttt{isAdditionalFlowStep} while preserving the original source and sink definitions. CodeQL can then combine the new steps with the flow segments it already models to recover a candidate path from the MCP tool input to the database call.

\textbf{Query Validation and Iterative Refinement.}
{MCP-TRIDENT} further incorporates two forms of feedback into the query generation process. \textbf{Compiler feedback} concerns the syntactic validity and type correctness of generated queries, while \textbf{analysis feedback} concerns the consistency between the hypothesized program behavior and the available static analysis evidence. These two forms of feedback address distinct sources of uncertainty, since a successfully compiled query may still fail to accurately represent the intended program relationships.

The output of this component is a collection of candidate static data-flow paths, each associated with its corresponding program locations and intermediate propagation steps. These paths constitute the input to the subsequent semantic confirmation component.

\subsection{Evidence-Grounded Vulnerability Confirmation}
\label{sec:semantic-confirmation}

\begin{figure*}[ht]
    \centering
    \includegraphics[width=0.9\textwidth]{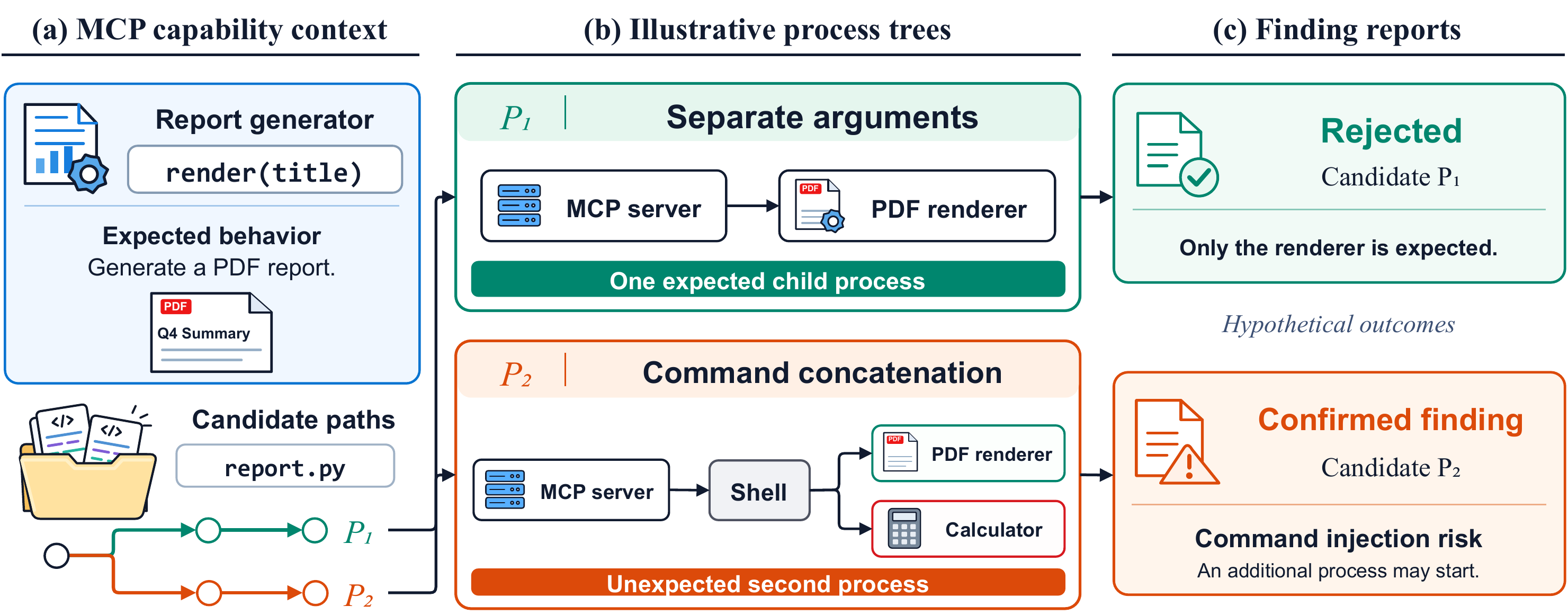}
    \caption{Evidence-grounded vulnerability confirmation in {MCP-TRIDENT}. Candidate paths are examined together with their MCP capability context and implementation evidence to determine whether they support a vulnerability finding.}
    \label{fig:semantic-confirmation}
\end{figure*}

The candidate paths recovered by the preceding component connect externally influenced inputs to security-sensitive operations. Whether these paths indicate vulnerabilities depends on how the inputs are used and whether the surrounding implementation adequately constrains their effects. {MCP-TRIDENT} therefore examines each candidate together with relevant repository code to determine whether it supports a vulnerability finding. Figure~\ref{fig:semantic-confirmation} illustrates this process using an MCP tool that generates PDF reports.

{MCP-TRIDENT} first associates each candidate path with the capability context established during repository understanding, including the exposed interface, its parameters, and the corresponding implementation. It then gathers the ordered path locations and the source context needed to interpret them. This context includes relevant callers, helper functions, validation logic, and configuration when they affect the behavior under examination. For the \texttt{render(title)} tool in Fig.~\ref{fig:semantic-confirmation}(a), this information establishes that command execution supports report generation and that the caller-supplied title contributes to the operation.

Using this evidence, {MCP-TRIDENT} employs an LLM to examine the candidate's input-to-operation relationship. The review considers whether the input is externally controllable, how it is transformed along the path, and which argument or expression carries it into the sensitive operation. It also examines the protections applied to that value and their relationship to the operation's execution semantics. A check is assessed according to the property it enforces, the value it constrains, and whether subsequent transformations preserve that constraint. This allows the review to distinguish checks that address the suspected vulnerability mechanism from checks that enforce unrelated properties. Each supporting conclusion must cite source locations, while unresolved relationships and assumptions are recorded explicitly.

Figure~\ref{fig:semantic-confirmation}(b) illustrates why this examination matters. Both $P_1$ and $P_2$ connect a report-generation request to command execution, but the implementations handle the supplied title differently. Along $P_1$, the title is passed as a separate argument to the renderer without shell interpretation. This provides evidence for rejecting the suspected shell-command-injection mechanism on that path.  
In path $P_2$, the title is embedded in command text parsed by the shell. The source code shows that the title can alter how the shell interprets the command, establishing a command injection vulnerability. 
Together, candidate path recovery and semantic confirmation form an end-to-end analysis that takes an MCP server repository as input and reports confirmed vulnerabilities. Each finding identifies the affected capability, traces the externally controlled input to the sensitive operation, and cites the source-code evidence that establishes why the operation is unsafe.

\section{Evaluation}
\label{sec:evaluation}

This section presents a comprehensive evaluation of {MCP-TRIDENT}, focusing on three research questions:

\begin{itemize}
    \item \textbf{RQ1: How effectively does MCP-TRIDENT detect real-world CVE cases in MCP server repositories while avoiding false positives on their corresponding patched versions?}
    \item \textbf{RQ2: To what extent does repository-adaptive CodeQL query generation contribute to MCP-TRIDENT's vulnerability detection performance?}
    \item \textbf{RQ3: How does MCP-TRIDENT perform across diverse MCP server implementations and vulnerability-related code flows of varying structural complexity?}
\end{itemize}

\subsection{Evaluation Setup}
\subsubsection{Datasets}
\label{subsec:dataset}

In this study, we investigate vulnerabilities in MCP server implementations that allow externally influenced inputs to reach security-sensitive operations. We broadly collected publicly disclosed CVEs associated with MCP projects from CVE records and security advisories\cite{nvd,github_security_advisories}. We then examined each record's affected component and vulnerability description to exclude issues in MCP clients or hosts, unrelated project components, and issues outside our server-side vulnerability scope.

Some CVE descriptions do not identify the affected source code or the exact revision in which the issue was fixed. For these cases, we traced the reported vulnerability through the upstream GitHub repository, consulting issue and pull-request discussions, commit history, and patch changes where available. 
We retained a case only after verifying the vulnerable implementation and identifying a subsequent revision that includes the corresponding fix.

These steps yield {MCP-RepoCVE}, comprising 129 CVEs organized into 114 vulnerable--fixed repository pairs from 112 upstream repositories. Multiple CVEs may share a pair when they correspond to the same vulnerable and fixed revisions. Conversely, one repository may contribute multiple pairs when its CVEs correspond to distinct vulnerable--fixed version boundaries. This can occur as the code evolves and later revisions introduce a new vulnerability after an earlier issue has been fixed. In MCP-RepoCVE, two repositories each contribute two pairs.

The dataset covers more than 2.4 million non-empty source lines and over 2,100 MCP tools. 
These snapshots span a broad range of MCP server implementations and provide substantial code volume for evaluating repository-level vulnerability detection.

\begin{table}[ht]
\centering
\small
\caption{Languages used in MCP server implementations in MCP-RepoCVE.}
\label{tab:dataset-languages}
\renewcommand{\arraystretch}{1.2}
\begin{tabular}{cc}
\toprule
\textbf{Language} & \textbf{Repositories} \\
\midrule
JavaScript/TypeScript & 71 \\
Python & 37 \\
Go & 6 \\
Rust & 4 \\
Java & 1 \\
\bottomrule
\end{tabular}
\end{table}

We report the programming languages used in the MCP server implementations across the repositories in MCP-RepoCVE. 
A repository may use multiple languages to implement its MCP server, in which case it is counted once for each language. The resulting language statistics are summarized in Table~\ref{tab:dataset-languages}.
Python and JavaScript/TypeScript are the most common languages in the dataset. 
Several existing MCP-specific static analyzers focus on Python and JavaScript/TypeScript, with more limited or no coverage for other languages, such as Go, Rust, and Java\cite{sun2026vipermcp,hou2026unsafebyflow,ridao2026mcpseclint}.
During dataset construction, we retained all cases within our MCP server vulnerability scope regardless of implementation language, creating a language-diverse benchmark for evaluating MCP-TRIDENT's repository-adaptive CodeQL query generation.

We also classify each CVE by the interface through which the affected server code is reached. Most cases involve arguments supplied through MCP tool calls, while others involve MCP resources. Servers exposed through HTTP, as in remote deployments rather than stdio-only operation, introduce additional entry points. In some cases, attacker-controlled values are read from HTTP request headers; in others, the vulnerable behavior is reached through HTTP or OAuth endpoints via submitted parameters or request bodies, or because an endpoint lacks the required authentication. 
Table~\ref{tab:dataset-entries} summarizes these groups. The predominance of tool-call cases is consistent with the widespread exposure of tools in deployed MCP servers. 
In its survey of Internet-accessible MCP servers, Censys reported that 88.3\% exposed tools, compared with 7.3\% for resources and 4.4\% for prompts~\cite{ellzey2026mcpinternet}.

\begin{table}[ht]
\centering
\small
\caption{Input entry points of CVEs in MCP-RepoCVE.}
\label{tab:dataset-entries}
\renewcommand{\arraystretch}{1.2}
\begin{tabular}{lr}
\toprule
\textbf{Input entry point} & \textbf{CVEs} \\
\midrule
MCP \texttt{tools/call} arguments & 116 \\
Request headers & 6 \\
HTTP/OAuth endpoints & 4 \\
MCP resources & 3 \\
% \midrule
% \textbf{Total} & \textbf{129} \\
\bottomrule
\end{tabular}
\end{table}

\subsubsection{Baselines}

We define our comparison set by examining prior MCP security research and publicly available tools that analyze MCP server implementations. 
We compare MCP-TRIDENT with three prior MCP-specific analysis systems—VIPER-MCP, MCP-BiFlow, and MCP-SecLint—and Tencent's open-source AI-Infra-Guard (AIG), whose GitHub repository had approximately 8,000 stars as of December 21, 2026\cite{sun2026vipermcp,hou2026unsafebyflow,ridao2026mcpseclint,tencent_ai_infra_guard_2026}. Several other prominent tools address important MCP security risks but target different problems. 
For example, Cisco MCP Scanner focuses on tool poisoning, prompt injection, and mismatches between capability descriptions and behavior, while this work studies vulnerabilities in MCP server implementation code\cite{cisco_mcp_scanner_2026}. We therefore exclude it from the baseline comparison.

The selected tools follow different analysis strategies. 
VIPER-MCP combines CodeQL-based data-flow analysis with dynamic prompt-based vulnerability validation, whereas MCP-BiFlow performs MCP-aware bidirectional data-flow analysis. MCP-SecLint uses AST-based taint tracking and middleware checks for JavaScript and TypeScript. 
Tencent AI-Infra-Guard (AIG), in contrast, uses an LLM-assisted, agent-style workflow to inspect MCP projects and reason about a broader range of security risks without defining a separate static rule for each vulnerability type. 
Tables~\ref{tab:baseline-languages} and~\ref{tab:baseline-vuln-types} summarize the languages and vulnerability types covered by these tools.
The static baselines support different subsets of programming languages and rely on predefined analyses for specific vulnerability types, so their coverage may not span the diverse MCP SDKs and implementation patterns found across server repositories. 
AIG uses a more open-ended, agent-based workflow, so we mark it as supporting all languages and vulnerability types listed in the tables.
Together, the selected baselines span a range of existing approaches to MCP server security, providing a relevant reference for examining MCP-TRIDENT's ability to identify vulnerabilities in MCP server implementations.

\begin{table}[ht]
\centering
\small
\caption{Language support of MCP-focused analyzers.}
\label{tab:baseline-languages}
\renewcommand{\arraystretch}{1.2}
\adjustbox{width=\linewidth}{%
\begin{tabular}{lcccc}
\toprule
\textbf{Tool} & \textbf{JavaScript} & \textbf{Python} & \textbf{Go} & \textbf{Other languages} \\
\midrule
VIPER-MCP   & \ding{51} & \ding{51} & -- & -- \\
MCP-BiFlow  & \ding{51} & \ding{51} & -- & -- \\
MCP-SecLint & \ding{51} & -- & -- & -- \\
AIG         & \ding{51} & \ding{51} & \ding{51} & \ding{51} \\
\midrule
\textbf{MCP-TRIDENT} & \ding{51} & \ding{51} & \ding{51} & \ding{51} \\
\bottomrule
\end{tabular}%
}
\end{table}

\begin{table}[ht]
\centering
\small
\caption{Vulnerability types addressed by MCP-focused analyzers.}
\label{tab:baseline-vuln-types}
\renewcommand{\arraystretch}{1.2}
\begin{tabular*}{\linewidth}{lccccc}
\toprule
\textbf{Tool} & \textbf{CMD} & \textbf{FILE} & \textbf{SSRF} & \textbf{SQLi} & \textbf{CODE} \\
\midrule
VIPER-MCP   & \ding{51} & \ding{51} & \ding{51} & -- & -- \\
MCP-BiFlow  & \ding{51} & \ding{51} & \ding{51} & \ding{51} & \ding{51} \\
MCP-SecLint & \ding{51} & -- & -- & -- & -- \\
AIG         & \ding{51} & \ding{51} & \ding{51} & \ding{51} & \ding{51} \\
\midrule
\textbf{MCP-TRIDENT} & \ding{51} & \ding{51} & \ding{51} & \ding{51} & \ding{51} \\
\bottomrule
\end{tabular*}

\vspace{3pt}
\begin{minipage}{\linewidth}
\footnotesize
\raggedright
\textit{Note.} 
CMD = command injection, 
FILE = path traversal and unsafe file operations, 
SSRF = server-side request forgery, 
SQLi = SQL injection,
CODE = code injection. 
%\ding{51} indicates support, and -- indicates no support.
\end{minipage}
\end{table}

\subsection{RQ1: Comparison with State-of-the-Art}
We run each tool on the vulnerable and fixed versions in MCP-RepoCVE.
For VIPER-MCP, we evaluate its static CodeQL stage, which reports findings in SARIF with a query identifier, message, code locations, and data-flow steps when available. 
MCP-BiFlow recovers both forward flows from MCP request inputs to sensitive operations and return flows from external or internal data to MCP-visible outputs; it then uses LLM to review candidate flows and record a decision, confidence, and rationale for each one. 
MCP-SecLint, in contrast, reports rule-based alerts rather than end-to-end data-flow paths, with each alert identifying a rule, severity, message, and code location. 
Across the three tools, we count a result as matching a dataset CVE only when its reported code evidence corresponds to that CVE's specific root cause.

AIG's MCP-Scan provides two workflows. The standalone CLI runs a faster single-stage audit intended for quick scans and CI/CD, and emits findings in SARIF format. The three-stage workflow adds project information collection and a separate vulnerability review around the code audit, producing a richer structured report with each finding's risk type, severity, code location, and remediation suggestion, as well as an overall security score. We run both workflows and examine their outputs.

\begin{table*}[ht]
\centering
\small
\caption{CVE-level results on MCP-RepoCVE.}
\label{tab:rq1-results}
\renewcommand{\arraystretch}{1.2}
\begin{adjustbox}{max width=\textwidth}
\begin{tabular}{llrrrrrr}
\toprule
\textbf{Tool} & \textbf{Model} & \textbf{Evaluable CVEs} &
\textbf{TP/FN/FP/TN} & \textbf{Precision} & \textbf{Recall} & \textbf{F1} & \textbf{Accuracy} \\
\midrule
VIPER-MCP & -- & 113/129 & 64/49/45/68 & 58.72\% & 56.64\% & 57.66\% & 58.41\% \\
MCP-SecLint & -- & 35/129 & 21/14/23/12 & 47.73\% & 60.00\% & 53.16\% & 47.14\% \\
\midrule
\multirow{2}{*}{MCP-BiFlow}
& Qwen3.5 & 122/129 & 17/105/8/114 & 68.00\% & 13.93\% & 23.13\% & 53.69\% \\
& DeepSeek-V4-Flash & 122/129 & 14/108/8/114 & 63.64\% & 11.48\% & 19.44\% & 52.46\% \\
\midrule
\multirow{2}{*}{AIG CLI}
& Qwen3.5 & 129/129 & 71/58/47/82 & 60.17\% & 55.04\% & 57.49\% & 59.30\% \\
& DeepSeek-V4-Flash & 129/129 & 106/23/104/25 & 50.48\% & 82.17\% & 62.54\% & 50.78\% \\
\midrule
\multirow{2}{*}{AIG three-stage}
& Qwen3.5 & 129/129 & 61/68/46/83 & 57.01\% & 47.29\% & 51.69\% & 55.81\% \\
& DeepSeek-V4-Flash & 129/129 & 107/22/100/29 & 51.69\% & 82.95\% & 63.69\% & 52.71\% \\
\midrule
\multirow{2}{*}{MCP-TRIDENT}
& Qwen3.5 & 129/129 & 118/11/50/79 & 70.24\% & 91.47\% & 79.46\% & 76.36\% \\
& DeepSeek-V4-Flash & 129/129 & 109/20/39/90 & 73.65\% & 84.50\% & 78.70\% & 77.13\% \\
\midrule
CodeQL (\texttt{default}) & -- & 129/129 & 59/70/59/70 & 50.00\% & 45.74\% & 47.77\% & 50.00\% \\
CodeQL (\texttt{se}) & -- & 129/129 & 88/41/80/49 & 52.38\% & 68.22\% & 59.26\% & 53.10\% \\
Semgrep CE & -- & 129/129 & 50/79/50/79 & 50.00\% & 38.76\% & 43.67\% & 50.00\% \\
\bottomrule
\end{tabular}
\end{adjustbox}

\end{table*}

MCP-TRIDENT produces a final vulnerability assessment supported by the generated CodeQL flow and the model's analysis of the relevant code. We associate an assessment with a dataset CVE only when its evidence matches the CVE's specific root cause. Thus, for each tool, the evaluation uses its final reported result while preserving any intermediate candidate or review output needed to explain how that result was obtained.

\subsubsection{Evaluation Metrics}

We evaluate each CVE on two repository revisions: one affected by the vulnerability and one containing its fix. A repository revision may be associated with multiple CVEs; in that case, we assess it separately for each CVE against that CVE's root cause. For each of the 129 CVEs, the affected revision is labeled positive and the patched revision is labeled negative. We group duplicate findings that refer to the same code issue and predict a positive result only when at least one finding group matches the CVE under evaluation. This gives 129 positive and 129 negative assessments, for a total of 258.

A true positive (TP) is a CVE correctly detected in its affected revision. A false negative (FN) is a CVE for which the tool reports no matching finding in that revision. A false positive (FP) occurs when the tool still reports a finding matching the CVE's root cause in the patched revision. A true negative (TN) occurs when it reports no such finding in the patched revision. We calculate the four standard metrics as follows:
\[
\begin{gathered}
\mathrm{Accuracy} = \frac{TP+TN}{TP+FP+FN+TN}, \\[4pt]
\mathrm{Precision} = \frac{TP}{TP+FP}, \\[4pt]
\mathrm{Recall} = \frac{TP}{TP+FN}, \\[4pt]
\mathrm{F1} = \frac{2\cdot\mathrm{Precision}\cdot\mathrm{Recall}}
{\mathrm{Precision}+\mathrm{Recall}}.
\end{gathered}
\]

\subsubsection{Result}
We also include CodeQL and Semgrep as general-purpose static analysis baselines because several vulnerability classes in MCP-RepoCVE, such as command injection and path traversal, also occur in conventional software. 
Since MCP-TRIDENT uses CodeQL as its analysis engine, running GitHub's built-in CodeQL query suites establishes what the same engine can detect using its standard security queries. 
We evaluate CodeQL 2.23.1 with two suites: \texttt{default},
which prioritizes high-precision security checks, and
\texttt{security-extended} (abbreviated as \texttt{se}),
which retains those checks and adds queries with lower
precision and severity.
Evaluating both suites lets us examine how a broader set of general-purpose queries affects detection and alert volume~\cite{github_codeql_cli_2025,github_codeql_query_suites}. 
We also run Semgrep CE 1.188.0 with its \texttt{p/security-audit} ruleset to provide a comparison with an independent rule-based scanner~\cite{semgrep_ce_2026,semgrep_security_audit_rules_2026}.

Table~\ref{tab:rq1-results} presents the CVE-level results on {MCP-RepoCVE}. 
Using Qwen3.5, {MCP-TRIDENT} achieves the highest recall (91.47\%) and F1 score (79.46\%). With DeepSeek-V4-Flash, it achieves the highest precision (73.65\%) and accuracy (77.13\%). 
The results with both LLMs exceed those of VIPER-MCP and MCP-SecLint, which likewise target vulnerabilities in MCP server implementations using static analysis, even when each baseline is evaluated only on its supported CVEs (113 for VIPER-MCP and 35 for MCP-SecLint).

% MCP-BiFlow achieves relatively high precision, but its recall remains low with both LLMs (13.93\% and 11.48\%). 
% This low recall largely stems from the limited coverage of statically generated candidate flows, leaving many target vulnerabilities without corresponding paths for subsequent LLM assessment. 
% We further investigate static path coverage and the factors affecting it in RQ2 and RQ3.
MCP-BiFlow achieves relatively high precision, but its recall remains low with both LLMs (13.93\% and 11.48\%). During our reproduction, we found that only part of its static rules were publicly available. 
This incomplete rule set produced few candidate flows, leaving many target vulnerabilities without paths for LLM assessment and contributing to the low recall in our experiments.
AIG, which uses open-ended agent-based analysis, reaches higher recall with DeepSeek-V4-Flash: 82.17\% in CLI mode and 82.95\% in three-stage mode. 
Its precision, F1, and accuracy remain below those of {MCP-TRIDENT}, indicating that its stronger recall does not translate into equally balanced detection results.

\begin{table*}[ht]
\centering
\small
\caption{Recorded LLM token usage on MCP-RepoCVE.}
\label{tab:model-token-usage}
\renewcommand{\arraystretch}{1.2}
\begin{adjustbox}{max width=\textwidth}
\begin{tabular}{llrrr}
\toprule
\textbf{Tool} & \textbf{Model} & \textbf{Input tokens} & \textbf{Output tokens} & \textbf{Total tokens} \\
\midrule
\multirow{2}{*}{AIG CLI} & Qwen3.5 & 107,573,408 & 976,317 & 108,549,725 \\
                        & DeepSeek-V4-Flash & 305,217,417 & 2,360,346 & 307,577,763 \\
\midrule[0.35pt]
\multirow{2}{*}{AIG three-stage} & Qwen3.5 & 173,368,209 & 2,982,260 & 176,350,469 \\
                                & DeepSeek-V4-Flash & 483,286,532 & 5,419,035 & 488,705,567 \\
\midrule[0.35pt]
\multirow{2}{*}{MCP-BiFlow} & Qwen3.5 & 2,045,395 & 4,487,405 & 6,532,800 \\
                           & DeepSeek-V4-Flash & 1,820,418 & 613,447 & 2,433,865 \\
\midrule[0.35pt]
\multirow{2}{*}{\textbf{MCP-TRIDENT}} & Qwen3.5 & 10,803,243 & 746,414 & 11,549,657 \\
                              & DeepSeek-V4-Flash & 13,057,688 & 1,214,287 & 14,271,975 \\                                                 
\bottomrule
\end{tabular}
\end{adjustbox}
\end{table*}

The general-purpose static-analysis baselines also remain below {MCP-TRIDENT}. CodeQL's \texttt{security-extended} suite reaches 68.22\% recall, exceeding \texttt{default} at 45.74\% and Semgrep CE at 38.76\%. Neither suite, however, matches the recall, F1, or accuracy of {MCP-TRIDENT}. Taken together, the results show that {MCP-TRIDENT} performs strongly across the reported CVE-level metrics while maintaining high recall on the dataset.

We also record LLM-token usage, as shown in Table~\ref{tab:model-token-usage}. 
MCP-BiFlow uses prompt-based LLM queries to review statically generated candidate flows, requiring relatively few interaction rounds and thus relatively low token consumption.
AIG's open-ended agent workflows use substantially more tokens than {MCP-TRIDENT}, and its more comprehensive three-stage pipeline also consumes more tokens than its faster CLI mode.
Our method uses more tokens than MCP-BiFlow, while remaining well below AIG's usage and achieving strong CVE-level detection results. 
This suggests that repository-adaptive analysis can provide an effective balance between model usage and detection performance.

\subsection{RQ2: Contribution to Static Path Recovery}

Repository-adaptive CodeQL rule generation, informed by the MCP SDKs and libraries used by a server and by its repository-specific code structure, syntax, and semantics, is a core component of MCP-TRIDENT. The subsequent vulnerability-confirmation module can assess only the candidate flows surfaced by this stage. When a root-cause-relevant flow is missed, the confirmation module lacks that evidence, which can limit the system's ability to identify the corresponding CVE. Thus, the quality of static path recovery affects the overall CVE detection result.
Therefore, in this section, we examine the contribution of repository-adaptive rule generation to MCP-TRIDENT's overall CVE detection performance. 
We organize the evaluation into two successive stages, moving from static path recovery to its effect on CVE detection.

\subsubsection{Static Path Coverage}

% \begin{table}[ht]
% \centering
% \small
% \caption{Static path output on vulnerable revisions.}
% \label{tab:rq2-static-path-coverage}
% \renewcommand{\arraystretch}{1.15}
% \begin{adjustbox}{width=\linewidth}
% \begin{tabular}{lrr}
% \toprule
% \textbf{Tool / rule set} & \textbf{Paths} & \textbf{Repository--language units} \\
% \midrule
% MCP-TRIDENT, generic rules & 1,847 & 81/123 \\
% MCP-TRIDENT, case rules & 471 & 52/123 \\
% MCP-TRIDENT, combined rules & \textbf{2,318} & \textbf{114/123} \\
% \midrule
% VIPER-MCP static CodeQL & 2,230 & 61/123 \\
% CodeQL, \texttt{default} & 1,634 & 37/123 \\
% CodeQL, \texttt{security-extended} & 4,201 & 66/123 \\
% \bottomrule
% \end{tabular}
% \end{adjustbox}
% \end{table}

\begin{table}[ht]
\centering
\small
\caption{Static path output on vulnerable revisions.}
\label{tab:rq2-static-path-coverage}
\renewcommand{\arraystretch}{1.15}
\begin{adjustbox}{width=\linewidth}
\begin{tabular}{lrr}
\toprule
\textbf{Tool / rule set} & \textbf{Paths} & \textbf{Covered / total} \\
\midrule
MCP-TRIDENT, generic rules & 1,847 & 80/119 \\
MCP-TRIDENT, case rules & 471 & 52/119 \\
MCP-TRIDENT, combined rules & \textbf{2,318} & \textbf{113/119} \\
\midrule
VIPER-MCP static CodeQL & 2,230 & 60/119 \\
CodeQL (\texttt{default}) & 1,634 & 35/119 \\
CodeQL (\texttt{se}) & 4,201 & 65/119 \\
\bottomrule
\end{tabular}
\end{adjustbox}
\end{table}

MCP-RepoCVE contains 112 repositories, and some repositories implement MCP server functionality in more than one language. We therefore count each repository--language combination once for every language used in its MCP server code, yielding 119 repository--language units. This subsection evaluates vulnerable revisions only. We consider a unit covered when its scan produces at least one static path.

Table~\ref{tab:rq2-static-path-coverage} reports both the number of paths produced and the number of covered repository--language units for each rule set. Path count describes output volume, while unit coverage shows how broadly the rules recover paths across implementations. More paths do not necessarily mean broader coverage, and a larger output can also increase the work required by subsequent analysis.

The generic rules recover 1,847 paths across 80 units. The repository-adaptive case rules recover 471 paths across 52 units. Combining them produces 2,318 paths across 113 units, 33 more units than the generic rules alone.

We also include VIPER-MCP's static results and the official CodeQL \texttt{default} and \texttt{security-extended} suites, since all use CodeQL-based analysis and allow comparison of repository--language coverage and path output.
VIPER-MCP covers 60 units, CodeQL (\texttt{default}) covers 35, and CodeQL (\texttt{se}) covers 65. These results place VIPER-MCP and CodeQL (\texttt{se}) closer to the generic-rule coverage of 80 units, while the combined MCP-TRIDENT rules cover 113. Although CodeQL (\texttt{se}) produces 4,201 paths, compared with 2,318 for the combined MCP-TRIDENT rules, its unit coverage is lower. The larger output of CodeQL (\texttt{se}) may reflect its broader set of general security queries, which can also report flows unrelated to the MCP-server vulnerabilities examined in this study; path volume alone therefore does not indicate how many reported flows are relevant to our analysis.

Overall, repository-adaptive rule generation broadens static path coverage across the dataset, supplying the subsequent vulnerability-confirmation stage with candidate flows from a wider range of repository--language units.

\subsubsection{CVE-Level Detection Performance}

We next assess how repository-adaptive rule generation affects MCP-TRIDENT's overall CVE-detection performance by comparing the complete pipeline with a variant that generates candidate paths using only generic CodeQL rules, while keeping the vulnerability-confirmation module unchanged.
Unlike the per-tool recall in RQ1, this ablation uses all 129 CVEs as the denominator to measure path generation's contribution to the complete MCP-TRIDENT pipeline; a CVE that a variant cannot identify, including one for which its rules produce no usable path, counts as a false negative.
As shown in Table~\ref{tab:rq2-dynamic-path-ablation}, when the confirmation module receives paths generated only by generic CodeQL rules, MCP-TRIDENT identifies 73 CVEs, for a recall of 56.59\%. 
With repository-adaptive path generation enabled, it identifies 118 CVEs and reaches 91.47\% recall, an increase of 45 detected CVEs and 34.88 percentage points.
This quantifies the contribution of repository-adaptive path generation to the overall tool.

\begin{table}[ht]
\centering
\small
\caption{Full-set CVE recall for the evaluated tools and MCP-TRIDENT variants.}
\label{tab:rq2-dynamic-path-ablation}
\renewcommand{\arraystretch}{1.15}
\begin{adjustbox}{max width=\linewidth}
\begin{tabular}{lrr}
\toprule
\textbf{Tool} & \textbf{TP (CVEs)} & \textbf{Recall} \\
\midrule
VIPER-MCP & 64/129 & 49.61\% \\
MCP-SecLint & 21/129 & 16.28\% \\
MCP-BiFlow & 17/129 & 13.18\% \\
AIG CLI & 106/129 & 82.17\% \\
AIG three-stage & 107/129 & 82.95\% \\
\midrule
CodeQL (\texttt{default}) & 59/129 & 45.74\% \\
CodeQL (\texttt{se}) & 88/129 & 68.22\% \\
Semgrep CE & 50/129 & 38.76\% \\
\midrule
MCP-TRIDENT (generic-only) & 73/129 & 56.59\% \\
MCP-TRIDENT (full pipeline) & 118/129 & 91.47\% \\
\bottomrule
\end{tabular}
\end{adjustbox}
\end{table}

To put these results in context, Table~\ref{tab:rq2-dynamic-path-ablation} also reports the CVE recall of the other baselines over the full set of 129 CVEs.
VIPER-MCP and CodeQL's \texttt{default} suite achieve recalls close to MCP-TRIDENT's generic-only variant (49.61\% and 45.74\%, compared with 56.59\%). 
Their reliance on predefined static rules aligns more closely with MCP-TRIDENT's generic-only setting, consistent with their similar recall.
CodeQL's \texttt{security-extended} suite reaches 68.22\% recall, exceeding MCP-TRIDENT's generic-only variant while remaining below the complete pipeline. 
This gain shows that extending a predefined rule set with additional security queries can improve on generic-rule coverage, while MCP-TRIDENT's repository-adaptive CodeQL rule generation yields a further increase.
AIG, which performs agent-based analysis, achieves comparable recall with its faster single-stage scan and more extensive three-stage pipeline, reaching 82.17\% and 82.95\%, respectively.
Both AIG modes achieve higher recall than the generic-rule baselines and CodeQL's \texttt{security-extended} suite, illustrating the detection capability of open-ended agent-based analysis. 
MCP-TRIDENT's repository-adaptive CodeQL rule generation raises recall further to 91.47\%, showing that our design can extend this capability for MCP-server vulnerability detection.

\subsection{RQ3: How Does Detection Performance Vary Across MCP Implementation Characteristics?}

Section~\ref{subsec:mcp-entry-diversity} discussed the diversity of MCP capabilities and server implementations, while RQ1 evaluated the tools' overall detection effectiveness. In RQ3, we examine MCP-TRIDENT and the baselines across concrete characteristics of the vulnerabilities and their implementations, assessing how effectively each tool identifies target CVEs under different conditions.

\begin{table*}[ht]
\centering
\small
\caption{CVE-level detection outcomes by input entry point on MCP-RepoCVE.}
\label{tab:rq3-by-entry}
\renewcommand{\arraystretch}{1.2}
\begin{tabular}{llcccc}
\toprule
\textbf{Tool} & \textbf{Model} & \textbf{Tool call (116)} & \textbf{Request headers (6)} & \textbf{HTTP/OAuth (4)} & \textbf{MCP resources (3)} \\
\midrule
VIPER-MCP & -- & 63/41/44/60 & 0/4/0/4 & 0/3/0/3 & 1/1/1/1 \\
\midrule
MCP-SecLint & -- & 21/14/23/12 & -- & -- & -- \\
\midrule
\multirow{2}{*}{MCP-BiFlow} & Qwen3.5 & 16/96/7/105 & 0/4/0/4 & 0/3/0/3 & 1/2/1/2 \\
 & DeepSeek-V4-Flash & 13/99/7/105 & 0/4/0/4 & 0/3/0/3 & 1/2/1/2 \\
\midrule
\multirow{2}{*}{AIG CLI} & Qwen3.5 & 65/51/43/73 & 1/5/1/5 & 3/1/3/1 & 2/1/0/3 \\
 & DeepSeek-V4-Flash & 94/22/95/21 & 5/1/3/3 & 4/0/3/1 & 3/0/3/0 \\
\midrule
\multirow{2}{*}{AIG three-stage} & Qwen3.5 & 56/60/41/75 & 3/3/1/5 & 0/4/3/1 & 2/1/1/2 \\
 & DeepSeek-V4-Flash & 97/19/90/26 & 4/2/4/2 & 3/1/4/0 & 3/0/2/1 \\
 \midrule
\multirow{2}{*}{\textbf{MCP-TRIDENT}} & Qwen3.5 & 107/9/45/71 & 5/1/0/6 & 4/0/3/1 & 2/1/2/1 \\
& DeepSeek-V4-Flash & 101/15/35/81 & 4/2/0/6 & 3/1/3/1 & 1/2/1/2 \\
\midrule
CodeQL (\texttt{default}) & -- & 51/65/50/66 & 4/2/4/2 & 2/2/2/2 & 2/1/3/0 \\
CodeQL (\texttt{se}) & -- & 79/37/70/46 & 4/2/4/2 & 3/1/3/1 & 2/1/3/0 \\
\midrule
Semgrep CE & -- & 41/75/41/75 & 3/3/3/3 & 4/0/4/0 & 2/1/2/1 \\
\bottomrule
\end{tabular}

\smallskip
{\footnotesize Each cell reports TP/FN/FP/TN.}
\end{table*}

\begin{table*}[ht]
\centering
\small
\caption{CVE detection across file and function spans on MCP-RepoCVE.}
\label{tab:rq3-flow-structure}
\renewcommand{\arraystretch}{1.2}
\begin{adjustbox}{max width=\textwidth}
\begin{tabular}{llrrrrr}
\toprule
\textbf{Tool} &
\textbf{Model} &
\textbf{Single-file cases (84)} &
\textbf{Cross-file cases (45)} &
\textbf{One function (49)} &
\textbf{Two functions (46)} &
\textbf{$\geq 3$ functions (34)} \\
\midrule
VIPER-MCP & -- & 44/74 (59.5\%) & 20/39 (51.3\%) & 23/43 (53.5\%) & 23/39 (59.0\%) & 18/31 (58.1\%) \\
MCP-SecLint & -- & 18/27 (66.7\%) & 3/8 (37.5\%) & 8/12 (66.7\%) & 7/14 (50.0\%) & 6/9 (66.7\%) \\
\midrule
\multirow{2}{*}{MCP-BiFlow}
  & Qwen3.5 & 15/80 (18.8\%) & 2/42 (4.8\%) & 9/47 (19.1\%) & 3/43 (7.0\%) & 5/32 (15.6\%) \\
  & DeepSeek-V4-Flash & 12/80 (15.0\%) & 2/42 (4.8\%) & 7/47 (14.9\%) & 3/43 (7.0\%) & 4/32 (12.5\%) \\
\multirow{2}{*}{AIG CLI}
  & Qwen3.5 & 52/84 (61.9\%) & 19/45 (42.2\%) & 28/49 (57.1\%) & 24/46 (52.2\%) & 19/34 (55.9\%) \\
  & DeepSeek-V4-Flash & 71/84 (84.5\%) & 35/45 (77.8\%) & 40/49 (81.6\%) & 38/46 (82.6\%) & 28/34 (82.4\%) \\
\multirow{2}{*}{AIG three-stage}
  & Qwen3.5 & 43/84 (51.2\%) & 18/45 (40.0\%) & 19/49 (38.8\%) & 25/46 (54.3\%) & 17/34 (50.0\%) \\
  & DeepSeek-V4-Flash & 70/84 (83.3\%) & 37/45 (82.2\%) & 41/49 (83.7\%) & 38/46 (82.6\%) & 28/34 (82.4\%) \\
\midrule
\multirow{2}{*}{\textbf{MCP-TRIDENT}}
  & Qwen3.5 & \textbf{78/84 (92.9\%)} & \textbf{40/45 (88.9\%)} & \textbf{44/49 (89.8\%)} & \textbf{44/46 (95.7\%)} & \textbf{30/34 (88.2\%)} \\
  & DeepSeek-V4-Flash & \textbf{72/84 (85.7\%)} & \textbf{37/45 (82.2\%)} & \textbf{40/49 (81.6\%)} & \textbf{41/46 (89.1\%)} & \textbf{28/34 (82.4\%)} \\
\midrule
CodeQL (\texttt{default}) & -- & 37/84 (44.0\%) & 22/45 (48.9\%) & 24/49 (49.0\%) & 19/46 (41.3\%) & 16/34 (47.1\%) \\
CodeQL (\texttt{se}) & -- & 56/84 (66.7\%) & 32/45 (71.1\%) & 31/49 (63.3\%) & 32/46 (69.6\%) & 25/34 (73.5\%) \\
Semgrep CE & -- & 34/84 (40.5\%) & 16/45 (35.6\%) & 21/49 (42.9\%) & 13/46 (28.3\%) & 16/34 (47.1\%) \\
\bottomrule
\end{tabular}
\end{adjustbox}

\smallskip
{\footnotesize Each cell reports detected CVEs / evaluable CVEs.}
\end{table*}

\subsubsection{Detection Across MCP Entry Points}

Section~\ref{sec:background-threat} describes how external inputs can reach MCP server code, while Section~\ref{subsec:dataset} classifies the 129 CVEs in {MCP-RepoCVE} by their entry points. 
We use these groups to examine how many CVEs each tool can evaluate and detect. 
Table~\ref{tab:rq3-by-entry} presents the results.

Among the non-tool-call cases it could evaluate, VIPER-MCP detected none of the four request-header cases or three HTTP/OAuth endpoint cases, and one of the two MCP resource cases.
Within its language and vulnerability-type coverage, MCP-SecLint had evaluable cases only in the tool-call group.
CodeQL (\texttt{default}) detected 4, 2, and 2 cases in the request-header, HTTP/OAuth endpoint, and MCP resource groups, respectively. 
CodeQL (\texttt{se}) detected 4, 3, and 2, adding one case in the second group while leaving the other two unchanged. 
This limited change suggests that the additional rules offer little added support for these MCP input types. 

Across the 13 CVEs associated with non-tool-call inputs, MCP-TRIDENT detected 11 with Qwen3.5 and 8 with DeepSeek-V4-Flash. 
The strongest result among the AIG configurations was 12 of 13, one more than MCP-TRIDENT's best result. 
This shows that an open-ended agent can perform well on these varied inputs, while MCP-TRIDENT also achieves substantial coverage with both LLMs. 
Since these CVEs form a small subset of the dataset, they provide limited evidence for a precise comparison, while still illustrating how the tools handle these less common input forms.

\subsubsection{Results on Cross-File and Multi-Function Flows}

Prior evaluations of static taint analysis have not only measured overall detection performance but also examined how analyzers handle challenging program structures, including flows across files and multiple function calls\cite{zhao2025benchmarkingphp,luo2022taintbench}.
We similarly examine how cross-file and multi-function flows affect the detection results of MCP-TRIDENT and the baselines. We inspect the audited root-cause flows for each CVE and group them by whether they remain within one file or cross files, and by the number of functions involved.
The root cause can be traced within a single file for 84 CVEs, while the reference flows for the other 45 span multiple files. By function span, 49 CVEs can be traced within one function, 46 span two functions, and 34 span three or more. 

Table~\ref{tab:rq3-flow-structure} presents the results.
VIPER-MCP, MCP-SecLint, and MCP-BiFlow all performed less well on cross-file cases than on single-file cases. For example, VIPER-MCP decreased from 59.5\% to 51.3\%, while MCP-SecLint decreased from 66.7\% to 37.5\%; MCP-BiFlow showed the same direction with both LLMs. Their results across function-span groups were less consistent and did not steadily decline as more functions were involved.
With Qwen3.5, AIG's three-stage workflow raised the detection rate for two-function flows from 52.2\% to 54.3\%, but lowered it for one-function flows from 57.1\% to 38.8\%. With DeepSeek-V4-Flash, the rate increased for cross-file flows from 77.8\% to 82.2\% and for one-function flows from 81.6\% to 83.7\%, while remaining unchanged in the two-function and three-or-more-function groups. These mixed results leave no consistent improvement attributable to the three-stage design across the structural groups.
CodeQL and Semgrep CE showed mixed results across the structural groups, with detection rates holding or rising in some groups and falling in others. Their rules captured some structurally complex flows, while the results varied across flow groups.

{MCP-TRIDENT} detected 40 of 45 cross-file cases with Qwen3.5 and 37 of 45 with DeepSeek-V4-Flash. 
For flows spanning at least three functions, it detected 30 of 34 and 28 of 34, respectively.
With either LLM, MCP-TRIDENT maintained a detection rate above 81\% across the file- and function-span groups, indicating that it can effectively analyze CVE-related flows in structurally complex code.
\section{Discussion}
\label{sec:discussion}
\subsection{Dependence on CodeQL}

We chose CodeQL as the static analysis engine for MCP-TRIDENT because it combines practical adoption with strong performance in prior evaluations. CodeQL supports customizable data-flow analysis across multiple languages and is integrated into GitHub's pull request workflow. GitHub reported in 2023 that more than 100,000 repositories used CodeQL for code scanning~\cite{github_codeql_adoption_2023,github_codeql_dataflow}. On CWE-Bench-Java, CodeQL detected more known vulnerabilities than the other conventional static analyzers evaluated by Li et al.~\cite{li2024iris}. Shen et al. likewise found that CodeQL achieved the highest precision among the tools they compared on sampled alerts from open-source embedded C/C++ projects~\cite{shen2025codeql}.

Like other static analyzers, CodeQL relies on an approximation of how values propagate through a program. Its standard models can miss intermediate steps even when the source and sink are both identified. For example, Ahmadpanah et al. found that tracking JavaScript flows through generator \texttt{yield} expressions and dynamically accessed object properties required additional propagation rules in their CodeQL analysis~\cite{ahmadpanah2025codex}. MCP-TRIDENT mitigates this limitation by iteratively refining its queries to capture how values are passed and transformed in each repository. Where the standard models leave a gap, the queries can add propagation steps for the relevant code patterns. In the audited results for MCP-RepoCVE, the refined queries recovered at least one path matching the root cause of each retained CVE, giving the confirmation stage a relevant candidate for every case in this evaluation.

\subsection{Scope of Benchmark Ground Truth}

MCP-RepoCVE establishes ground truth for disclosed vulnerabilities and their corresponding vulnerable and patched revisions. 
Establishing ground truth at the data-flow level would require identifying and reviewing benign flows throughout each codebase. 
This involves tracing values across functions and checking whether input constraints and validation checks make each flow safe in context. 
Prior work on static-analysis benchmarks has noted that such exhaustive annotation is difficult even with expert review~\cite{nunes2018benchmarking}. 
The reported accuracy therefore measures how often a tool correctly classifies an evaluated revision with respect to its target CVE, consistent with the scope of the benchmark's ground truth.
\section{Related Work}
\label{sec:related-work}

\subsection{MCP Security Surveys and Taxonomies}
\label{sec:related-mcp-surveys}

Early work by Hou et al., first circulated in 2025, examined MCP architecture, adoption, and security. Their survey maps threats to the creation, deployment, operation, and maintenance of an MCP server, and distinguishes risks introduced by malicious developers, external attackers, malicious users, and security flaws~\cite{hou2026mcplandscape}. Later in 2025, Yang et al. introduced MCPSecBench. Its revised taxonomy groups 17 attack types across four surfaces spanning the client, protocol, server, and host~\cite{yang2026mcpsecbench}. In 2026, Anbiaee et al. compared MCP, A2A, Agora, and ANP by assessing the likelihood and impact of protocol threats at different lifecycle stages~\cite{anbiaee2026agentprotocols}. These studies describe when risks arise, which components they affect, and how they compare across protocols.

\subsection{Detection of MCP Security Threats}
\label{sec:related-mcp}

One line of research studies malicious MCP servers and manipulated tool content. Song et al. characterize attacks involving poisoned tools, changes to previously trusted servers, and malicious external resources~\cite{song2025beyond}. MCPTox evaluates how agents respond to instructions embedded in tool metadata~\cite{wang2026mcptox}. On the detection side, Cisco's MCP Scanner combines rules and model-based checks to flag suspicious tool content and behavior~\cite{cisco_mcp_scanner_2026}. Connor combines inspection before execution with observation during execution to identify behavior that deviates from a tool's inferred purpose~\cite{huang2026connor}.

Fewer of these studies focus directly on flaws in the code that implements legitimate MCP capabilities. MCP-SecLint uses dedicated checks for issues such as unsafe command execution and token passthrough in JavaScript and TypeScript servers~\cite{ridao2026mcpseclint}. MCP-BiFlow recovers MCP entry points and analyzes both request and return flows, although reflective dispatch, dynamically generated handlers, and framework wrappers can obscure those flows~\cite{hou2026unsafebyflow}. VIPER-MCP combines static taint analysis with runtime confirmation for three vulnerability classes. Its confirmation stage requires an executable server and access to the dependencies needed for the tested behavior~\cite{sun2026vipermcp}. Across these approaches, a remaining challenge is to follow externally supplied values through the different ways repositories implement MCP capabilities, including when the relevant handler is registered indirectly or its arguments are forwarded through custom code.

\subsection{Static Analysis for Vulnerability Detection}
\label{sec:related-taint}
\label{sec:related-llm-analysis}

Static taint analysis has long been used to detect vulnerabilities by tracing untrusted data to security-sensitive operations. TAJ demonstrated the value of modeling framework behavior explicitly when applying taint analysis to Java web applications~\cite{tripp2009taj}. CodeQL provides a configurable implementation of this analysis and can report the intermediate steps of a data-flow path~\cite{github_codeql_dataflow,github_codeql_path}. Subsequent work has examined how to obtain the specifications that guide the analysis. InspectJS combines code similarity and analyst feedback to infer JavaScript library sinks~\cite{dutta2022inspectjs}. IRIS uses LLMs to infer taint specifications and assess CodeQL alerts in context, while SemTaint also uses LLMs to recover unresolved call edges and summarize propagation through dependencies~\cite{li2024iris,semtaint2026}.

Drawing on these ideas, {MCP-TRIDENT} uses a repository's capability registrations, dispatch logic, and argument bindings to generate and refine CodeQL queries for that repository. It then assesses the recovered paths against the intended behavior of each capability and the security checks applied along the path.
\section{Conclusion}
\label{sec:conclusion}

In this paper, we present {MCP-TRIDENT}, a repository-level method for identifying vulnerabilities in MCP server implementations. It identifies the MCP SDKs and server libraries used by each repository and analyzes how their registration and dispatch mechanisms route MCP requests and capability inputs to handlers. Based on the resulting map of handlers and input values, {MCP-TRIDENT} combines reusable CodeQL models with dynamically generated queries tailored to the repository to recover candidate data flows. An evidence-grounded semantic module then examines each flow together with the relevant capability and repository context to determine whether it indicates a vulnerability.

To evaluate {MCP-TRIDENT} and existing tools, we curated {MCP-RepoCVE} from publicly disclosed CVEs and upstream repository evidence, verifying vulnerable and fixed revisions through available advisories, issues, pull requests, commits, and patches. It contains 129 CVEs organized into 114 vulnerable--fixed repository pairs from 112 repositories, covering more than 2.4 million non-empty source lines and over 2,100 MCP tools. In the end-to-end evaluation, {MCP-TRIDENT} achieved best-observed recall of 91.47\% and F1 of 79.46\%, with precision reaching 73.65\% and accuracy reaching 77.13\%. The ablation study showed that adding repository-adaptive queries to the generic rules increased static path coverage from 80 to 113 of 119 repository--language units, while the number of paths rose from 1,847 to 2,318. Overall CVE recall increased from 56.59\% (73 CVEs) with generic rules alone to 91.47\% (118 CVEs) with the full pipeline. 
Further analysis across MCP entry points and implementation characteristics showed that MCP-TRIDENT maintained strong detection performance across varied server code and helped characterize the cases that remain challenging.

Together, these results demonstrate the value of combining MCP-aware entry analysis, repository-adaptive CodeQL query generation, and evidence-grounded semantic assessment for identifying vulnerabilities across diverse MCP servers. 
Future work will complement this analysis with controlled runtime validation and examine how deployment conditions shape the reachability and impact of identified vulnerabilities.

\section*{Acknowledgment}
We used OpenAI Codex to assist with developing and debugging batch scripts for the comparative experiments in Section 4, including running baseline tools, collecting outputs, and handling failed executions and retries. It also assisted with reviewing experimental workflows and revising selected passages in the Abstract, Introduction, Evaluation, and Conclusion. The authors inspected the scripts and tool outputs, verified the reported results, and take full responsibility for the experiments and manuscript.

\bibliographystyle{IEEEtran}
\bibliography{references}
\end{document}